\documentclass{article}
\usepackage[preprint,nonatbib]{neurips_2025}
\usepackage[utf8]{inputenc}
\usepackage[T1]{fontenc}
\usepackage{amsmath,amssymb,amsfonts}
\usepackage{graphicx}
\usepackage{booktabs,multirow}
\usepackage{microtype}
\usepackage{url}
\usepackage{cite}
\usepackage[hidelinks]{hyperref}
\hypersetup{
  pdftitle={Self-Supervised Channel Charting from RSRP-Only Measurements of Commodity 5G Terminals},
  pdfauthor={Jiqin Zhang, Zihan Zhang, Mingxing Gu, Kun Zhao}
}
\newcommand{\z}{\mathbf{z}}
\newcommand{\x}{\mathbf{x}}
\newcommand{\R}{\mathbb{R}}
\title{Self-Supervised Channel Charting from RSRP-Only Measurements of Commodity 5G Terminals}
\author{%
  Jiqin Zhang$^{1,*}$\quad Zihan Zhang$^{2}$\quad
  Mingxing Gu$^{1}$\quad Kun Zhao$^{1}$\\[3pt]
  {\small $^{1}$School of Information and Electronic Engineering}\\
  {\small (School of Integrated Circuits Science and Engineering)}\\
  {\small East China Normal University, Shanghai, China}\\
  {\small $^{2}$College of Elite Engineers, Nankai University, Tianjin, China}\\[3pt]
  {\small \texttt{\{jqzhang, 52215904005\}@stu.ecnu.edu.cn}}\\
  {\small \texttt{kzhao@ce.ecnu.edu.cn}, \texttt{240108090037@sii.edu.cn}}\\
  {\small $^{*}$Corresponding author: \texttt{jqzhang@stu.ecnu.edu.cn}}
}
\date{}
\begin{document}
\maketitle
\begin{abstract}
Most channel charting methods use channel state information unavailable
in commodity 5G terminal logs. We investigate charting from the sparse
reference signal received power (RSRP) measurements reported by these
terminals. A recurrent encoder maps five-frame windows of normalized
RSRP and observed-cell masks to a two-dimensional chart. Training uses
temporal smoothness, variance and covariance penalties, and a gyroscope
turn-angle loss, without position labels in the optimization objective.
Experiments use two indoor 5G datasets collected with a commodity phone.
In the larger scene, the median error after global chart alignment is
2.53\,m, compared with 3.21\,m for principal component analysis. A
leave-day-out evaluation gives 2.46\,m, although data from those days had
already informed preliminary design choices. Comparisons with matched input
windows identify temporal smoothness as the main source of improvement:
linear slow feature analysis reaches 2.96\,m, and a multilayer perceptron
trained with the same objective performs similarly to the recurrent
encoder. Replacing the gyroscope targets with zeros yields essentially
the same results, indicating that the turn loss mainly regularizes
smoothness in these datasets. The observed-cell mask improves accuracy
in the hall but slightly worsens it in the office. These results support
RSRP-based charting while showing that the benefits of sensor information
and missingness features depend on the measurement setting.
\end{abstract}

\section{Introduction}
Satellite positioning is unreliable indoors, where signal blockage and
multipath limit accuracy~\cite{mogyorosi2022positioning}. Existing 5G
networks offer another source of positioning measurements without
dedicated localization infrastructure~\cite{tedeschini2023feasibility}.
In this study, the terminal logs contain physical cell identities (PCIs)
and reference signal received power (RSRP), a standardized radio
measurement~\cite{3gpp38215}. They do not contain the channel state
information (CSI) or angle-delay profiles used by many channel charting
methods~\cite{studer2018cc,stephan2024angle}.

Channel charting (CC)~\cite{studer2018cc,ferrand2023magazine} learns
low-dimensional coordinates from radio measurements, with the aim of
preserving spatial neighborhoods without position labels in the training
objective. Applying it to terminal-reported RSRP is difficult. Each
frame contains only a few integer-valued measurements, and similar frames
occur at different positions. Neighbor cells can be absent because of
coverage or the terminal's measurement schedule. Missing entries may
therefore carry information, but their interpretation depends on how
the logs were collected.

Temporal context provides an additional constraint. Consecutive
measurements from a slowly moving terminal should map to nearby chart
coordinates. Smoothness alone, however, admits a constant chart and
must be combined with constraints against collapse. A gyroscope may
provide turn information during training, but an improvement in angular
smoothness does not establish that the chart follows the actual
trajectory. Controlled comparisons are needed to separate these effects.

We study this setting on two measured indoor 5G datasets. The paper
makes the following contributions:
\begin{itemize}
\item We construct charts from short windows of RSRP and binary
      observed-cell masks using temporal smoothness and variance/covariance
      regularization. The encoder uses only the radio features at inference.
\item We compare the recurrent encoder with windowed PCA, linear slow
      feature analysis, and an MLP trained with the same objective.
      Separate loss ablations and zero-target gyroscope controls identify
      the components responsible for the measured gains.
\item We evaluate transfer to held-out days, additional missing cells at
      inference, and masked-reconstruction pretraining. These tests show
      where the method remains useful and where its benefits depend on
      the scene or evaluation protocol.
\end{itemize}
The main experiment measures chart quality after global alignment.
Leave-day-out results use training-day alignment but retain the
limitation that preliminary design choices involved all collection days.

\section{Related Work}
\textbf{Channel charting.} The original CC formulation used CSI from
massive-MIMO arrays~\cite{studer2018cc}. Subsequent work studied
representation-constrained autoencoders~\cite{huang2019improving},
Siamese~\cite{lei2019siamese} and triplet~\cite{ferrand2021triplet}
networks, time- and dissimilarity-based
metrics~\cite{stahlke2023indoor,stephan2024angle}, and distributed-MIMO
charts in real-world coordinates~\cite{taner2025realworld}. These
approaches exploit channel features richer than the sparse RSRP logs
available here. Velocity-based CC~\cite{stahlke2024velocity} uses
odometry or other velocity estimates, while Richner et
al.~\cite{richner2026orientation} estimate position and orientation from
CSI. We test gyroscope yaw increments as a training signal without
introducing metric displacement targets. Other studies address varying
radio-link availability through variable-input
encoders~\cite{pirkl2026resilient} and incomplete channel measurements
through tensor models~\cite{chen2025tensor}. Our experiments instead
measure whether explicitly encoding which RSRP entries are observed
helps charting from terminal logs.

\textbf{Temporal learning and regularization.} Slow feature analysis
(SFA)~\cite{wiskott2002sfa} minimizes temporal variation under variance
and decorrelation constraints, with nonlinear features obtained through
an input expansion. We use a learned nonlinear encoder and compare it
with linear SFA on the same input windows. The variance and covariance
penalties are adapted from VICReg~\cite{bardes2022vicreg}; in a
two-dimensional chart, their effect can be assessed through the ratio of
principal spreads. We also test masked-reconstruction pretraining, a
learning strategy reviewed for wireless foundation
models~\cite{cheraghinia2026wpfm}, before applying the charting objective.

\section{Method}
\subsection{Problem Setup and Features}
The input uses a fixed vocabulary of $P=10$ cells observed across the
two scenes, with five cells per scene. At sample $t$, RSRP is available
for only a subset. For each cell, we normalize the integer dBm readings
using the median and interquartile range (IQR) of its observed values.
The leave-day-out protocol estimates these statistics from training days
only. Missing values are set to zero in the normalized vector. Since
zero can also represent an observed value at the median, we append a
binary mask $\mathbf{m}_t\in\{0,1\}^{P}$ indicating which cells were
observed. With normalized RSRP $\mathbf{r}_t\in\R^{P}$, the frame
feature is $\x_t=[\mathbf{r}_t;\mathbf{m}_t]\in\R^{20}$. Duplicate
PCIs retain the stronger reading. Cells with fewer than five
observations use a median of $-100$\,dBm and an IQR of 20\,dB; all IQRs
are floored at 1\,dB.

\begin{figure}[t]
\centering
\includegraphics[width=0.65\linewidth]{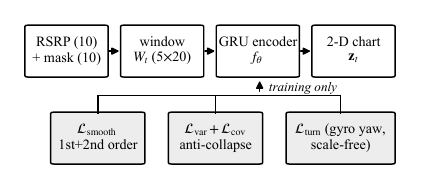}
\caption{Framework. A GRU maps a window of RSRP-plus-mask frames to a
2-D chart coordinate. The training objective combines temporal smoothness,
variance/covariance regularization, and a gyroscope turn loss. Position
labels do not enter the loss.}
\label{fig:framework}
\end{figure}

The encoder processes a centered five-frame window
$W_t=(\x_{t-2},\dots,\x_{t+2})$ at 5\,Hz. A two-layer gated recurrent
unit (GRU)~\cite{cho2014gru} with hidden size 128 feeds its last hidden
state to a multilayer perceptron (MLP) head, producing
$\z_t=f_\theta(W_t)\in\R^2$ (Fig.~\ref{fig:framework}). The centered
window requires 0.4\,s of look-ahead for online use.

\subsection{Self-Supervised Objective}\label{sec:objective}
Training minimizes
\begin{equation}
\mathcal{L}=\lambda_s\mathcal{L}_{\mathrm{smooth}}
 +\lambda_v\mathcal{L}_{\mathrm{var}}
 +\lambda_c\mathcal{L}_{\mathrm{cov}}
 +\lambda_g\mathcal{L}_{\mathrm{turn}},
\label{eq:total}
\end{equation}
with $\lambda_s{=}0.1$, $\lambda_v{=}1$, $\lambda_c{=}0.5$, and
$\lambda_g{=}0.05$. Active terms use the same weights in all
configurations and both scenes. These settings were fixed in preliminary
hall experiments: reducing $\lambda_v$ and $\lambda_c$ by a factor of
ten produced narrow charts, and $\lambda_g=0.05$ gave the lowest hall
errors among 0.05, 0.1, 0.3, and 1. Larger turn weights distorted the
chart. Position labels were used to assess these preliminary runs but
are absent from the optimization objective. The model-selection
limitation is discussed in Sec.~\ref{sec:robust}.

\textbf{Temporal smoothness.} Similar RSRP frames can occur at different
positions, whereas nearby samples in a slowly moving trajectory usually
come from nearby positions. We use this temporal relation to constrain
the chart. To include enough nearby samples in each batch, we draw 93
center samples from the time-ordered sequence of all sessions and add
samples at offsets $\{0,\pm1,\pm2,\pm3,\pm5,\pm10\}$. After removing
duplicates, random samples fill the batch to $B=1024$. The batch is then
sorted by time. If $\tilde\z_j$ denotes its $j$th chart point, the loss
penalizes first- and second-order differences with equal weights:

\begin{equation}
\begin{aligned}
\mathcal{L}_{\mathrm{smooth}}
 &=\frac{1}{2(B-1)}\sum_{j=1}^{B-1}\big\|\tilde\z_{j+1}-\tilde\z_j\big\|^2\\
 &\quad+\frac{1}{2(B-2)}\sum_{j=2}^{B-1}\big\|\tilde\z_{j+1}-2\tilde\z_j+\tilde\z_{j-1}\big\|^2.
\end{aligned}
\label{eq:smooth}
\end{equation}
The first-order term penalizes separation between successive batch points;
the second-order term penalizes changes in their displacement vectors. Because a sorted batch holds
several neighborhoods, consecutive points are not always adjacent
frames: 55\% of the pairs are 0.2\,s apart, 36\% span 2 or 5 frames, and
9\% join two distant neighborhoods (median 1{,}200 frames apart). The
loss therefore acts on several time scales at once;
Sec.~\ref{sec:robust} tests which of them matter.

\textbf{Variance/covariance regularization.} Mapping every window to the
same point makes the smoothness loss zero. Charts can also contract
toward a line unless variation is maintained along both axes. We adapt
the batch-statistic penalties of VICReg~\cite{bardes2022vicreg} to
discourage these forms of collapse. They avoid treating arbitrary
sample pairs as negatives, which could separate repeated visits to the
same location. For per-axis standard deviations $\sigma_x,\sigma_y$
and covariance matrix $C$, the penalties are

\begin{align}
\mathcal{L}_{\mathrm{var}}&=\frac{1}{2}\sum_{d\in\{x,y\}}\max\big(0,\,1-\sigma_d\big)^2,\label{eq:var}\\
\mathcal{L}_{\mathrm{cov}}&=\frac{1}{2}\sum_{a\neq b}C_{ab}^{2}.\label{eq:cov}
\end{align}
The variance penalty is active when either axis has standard deviation
below one. The covariance penalty discourages correlation between axes,
including diagonal-line collapse that a per-axis variance check can
miss. Both are soft penalties; their effects are evaluated separately in
Sec.~\ref{sec:discussion}.

\textbf{Gyroscope turn-angle consistency.} The preceding losses do not
directly constrain trajectory turns. We therefore test whether gyroscope
yaw increments provide useful angular supervision. Integrating angular
velocity avoids the double integration of acceleration used for inertial
displacement estimates~\cite{harle2013survey}, although yaw estimates
remain subject to sensor error. The resulting loss compares turns
without assigning a metric length to chart segments.

The gyroscope yaw rate
is trapezoidally integrated between consecutive RSRP timestamps into
heading increments; its sign convention is checked against the phone's
orientation sensor, without ground truth. Every consecutive sample triple
$(p,c,n)=(t{-}1,t,t{+}1)$ of a session is a training triple whose target
$\Delta\psi_{\mathrm{gyro}}$ is the mean of its two increments, i.e.,
the heading change between the midpoints of the two segments. The terminal
is rigidly mounted on a differential-drive base that moves forward and
rotates in place at the ends of raster lines, so device yaw increments
equal trajectory heading changes while moving; in-place rotations produce
near-zero chart segments and are suppressed by the length weight below
(hand-held use would need a stable device-to-body attitude, not
evaluated here). With chart segments
$\mathbf{a}=\z_c-\z_p$ and $\mathbf{b}=\z_n-\z_c$, the chart turn is
$\Delta\psi_{\mathrm{chart}}=\operatorname{wrap}\!\left(
\operatorname{atan2}(b_y,b_x)-\operatorname{atan2}(a_y,a_x)\right)$, with
$\operatorname{wrap}(\cdot)$ mapping an angle to $(-\pi,\pi]$, and the
loss is the bounded, periodic mismatch
\begin{equation}
\mathcal{L}_{\mathrm{turn}}
 =\frac{\sum_i w_i\left[1-\cos\!\big(\Delta\psi_{\mathrm{chart}}^{(i)}
 -\Delta\psi_{\mathrm{gyro}}^{(i)}\big)\right]}{\sum_i w_i},
\label{eq:turn}
\end{equation}
where $w_i$ multiplies a sampling-gap confidence $e^{-\Delta t_i/4\,\mathrm{s}}$
($\Delta t_i$ the longer of the two sampling intervals) by a segment-length
weight $\min\!\big(1,\;\ell_i/\mathrm{median}(\ell)\big)$, $\ell_i$ being the
shorter of the two chart segments; nearly static triples, for which
$\operatorname{atan2}$ is noise-dominated, are thereby down-weighted. Gradients are stopped through both
weights; the confidence is clipped to
$[0.05,1]$ and the denominator floored. Equation~\eqref{eq:turn} is
invariant to global rotation, translation, and scale of the chart but
not to reflection, which the evaluation resolves separately.

\textbf{Training.} Learned configurations use AdamW with learning rate
$10^{-3}$, weight decay $10^{-4}$, gradient clipping at 5, and 8 batches
per epoch. Training runs for 120 epochs, and evaluation uses the final
model. Position labels do not enter gradient-based optimization, but
they informed the preliminary design and weight choices described
above. Learned configurations use 5 random seeds unless stated
otherwise; the missingness study uses 3. Deterministic baselines are run
once.

\section{Experiments}\label{sec:results}
\subsection{Datasets, Protocol, and Configurations}
\begin{figure}[t]
\centering
\includegraphics[width=0.72\linewidth]{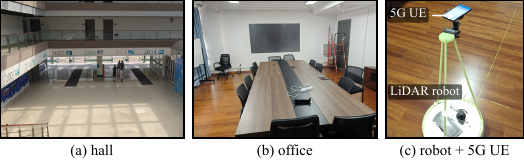}
\caption{Measurement setup: (a) hall and (b) office, each served by five
indoor pRRUs (band n78); (c) the 5G phone on the LiDAR robot, whose
poses provide reference positions for model selection, alignment, and
evaluation.}
\label{fig:setup}
\end{figure}

We measured two real indoor 5G scenes, a hall and an office, each
served by five pico remote radio units (pRRUs) in band n78
(Fig.~\ref{fig:setup}). A commodity phone (Samsung Galaxy S22) logs the
synchronization-signal RSRP (SS-RSRP) and PCI of the serving and
neighbor cells from its New Radio (NR) measurement reports at about
5\,Hz, on average 3.7 (hall) and 3.2 (office) cells per frame, and its
gyroscope at about 10\,Hz. Phone and robot clocks are aligned to UTC,
and gyroscope samples are interpolated to the RSRP timestamps. The phone
is rigidly mounted on a robot localized by LiDAR simultaneous
localization and mapping (SLAM), which follows raster-scan and
random-walk paths at up to 0.4\,m/s. Its poses provide reference
positions for preliminary model selection, chart alignment, and
evaluation; they do not enter the training loss. The hall was recorded on six days between December 2025
and January 2026 (30 sessions, one of them static) and covers
${\approx}12.4\times9.9$\,m with $N{=}169{,}052$ samples; the office was
recorded on two days in March 2026 (13 sessions) and covers
${\approx}5.9\times4.9$\,m with $N{=}27{,}523$. Windows are built over
the time-ordered sequence in the transductive experiments and within
each session in the leave-day-out protocol.

The main experiment is transductive: the encoder is trained on all
unlabeled samples of a scene, and the chart is evaluated on the same
samples; Sec.~\ref{sec:robust} adds a test on unseen days. A chart has
no absolute position, orientation, or scale, so before measuring errors
we fit one global similarity transform (Procrustes
alignment~\cite{gower1975procrustes}) from the chart to the ground
truth. We report the median and 90th-percentile localization error
after this alignment (CE50/CE90) and, following CC
practice~\cite{ferrand2023magazine,venna2001neighborhood}, scale-free
chart-quality metrics: Kruskal stress (KS$\downarrow$), how well chart
distances preserve true distances; trustworthiness (TW$\uparrow$),
whether chart neighbors are true neighbors; continuity (CT$\uparrow$),
whether true neighbors stay neighbors ($k{=}10$); and
AngleErr$\downarrow$, the mean mismatch in degrees between chart and
gyroscope turn angles of consecutive samples (reflection resolved). The
ratio $\sigma_{\min}/\sigma_{\max}$ of the chart's smallest to largest
principal spread detects collapse: values near 0 mean a line.
Neighborhood metrics use a fixed 3000-point subsample, error metrics all
samples. The ``Centroid'' rows of Tables~\ref{tab:main}
and~\ref{tab:baselines} place every sample at the center of the reference
positions, providing a constant-prediction baseline.

\textbf{Configurations and baselines.} Table~\ref{tab:main} compares
configurations under a common preprocessing and evaluation protocol:
C0 is PCA on individual 20-d frames; C1 uses a GRU with variance and
covariance penalties and random batches; C2 adds temporal-neighbor
batches; C3 adds the smoothness loss; and C4 adds the gyroscope turn
loss. C4$^{-\mathrm{VC}}$ removes both variance and covariance terms.
The C0-to-C1 comparison changes the window, encoder, and objective
together; subsequent comparisons isolate individual additions. UMAP~\cite{mcinnes2018umap},
$t$-SNE~\cite{maaten2008tsne}, and Isomap~\cite{tenenbaum2000isomap}
use the same per-frame features. Table~\ref{tab:baselines} also includes
PCA and SFA on five-frame windows and an MLP trained with the C4 objective.

\begin{table}[!t]
\centering
\caption{Module chain on both scenes (5-seed mean$\pm$std; C0 deterministic).
CE50/CE90 in meters after global Procrustes alignment. Bold: best per
column, excluding the centroid row and the collapsed C4$^{-\mathrm{VC}}$;
$\sigma_{\min}/\sigma_{\max}$ is a collapse check, not a score (ground
truth 0.72 hall, 0.92 office). Results are divided into two panels for readability.}
\label{tab:main}
\footnotesize
\setlength{\tabcolsep}{4pt}
\textbf{(a) Aligned errors and Kruskal stress}\par\smallskip
\begin{tabular}{llccc}
\toprule
Scene & Config & CE50$\downarrow$ & CE90$\downarrow$ & KS$\downarrow$\\
\midrule
\multirow{7}{*}{hall} & Centroid (constant) & 3.26 & 4.83 & --\\
 & C0 (PCA) & 3.21 & 4.85 & 0.783\\
 & C1 (+GRU) & 3.19{\scriptsize$\pm$0.04} & 4.81{\scriptsize$\pm$0.02} & 0.706{\scriptsize$\pm$0.036}\\
 & C2 (+temporal batch) & 3.20{\scriptsize$\pm$0.05} & 4.81{\scriptsize$\pm$0.03} & 0.708{\scriptsize$\pm$0.032}\\
 & C3 (+smooth) & \textbf{2.52}{\scriptsize$\pm$0.14} & \textbf{4.20}{\scriptsize$\pm$0.15} & \textbf{0.535}{\scriptsize$\pm$0.019}\\
 & C4 (full) & 2.53{\scriptsize$\pm$0.14} & 4.22{\scriptsize$\pm$0.12} & 0.537{\scriptsize$\pm$0.021}\\
 & C4$^{-\mathrm{VC}}$ & 3.23{\scriptsize$\pm$0.03} & 4.83{\scriptsize$\pm$0.01} & 0.711{\scriptsize$\pm$0.024}\\
\midrule
\multirow{7}{*}{office} & Centroid (constant) & 2.25 & 2.92 & --\\
 & C0 (PCA) & 2.18 & 2.91 & 0.812\\
 & C1 (+GRU) & 2.17{\scriptsize$\pm$0.02} & \textbf{2.89}{\scriptsize$\pm$0.01} & 0.744{\scriptsize$\pm$0.019}\\
 & C2 (+temporal batch) & 2.19{\scriptsize$\pm$0.02} & 2.91{\scriptsize$\pm$0.03} & 0.719{\scriptsize$\pm$0.021}\\
 & C3 (+smooth) & 2.17{\scriptsize$\pm$0.01} & 2.94{\scriptsize$\pm$0.02} & 0.630{\scriptsize$\pm$0.006}\\
 & C4 (full) & \textbf{2.14}{\scriptsize$\pm$0.01} & \textbf{2.89}{\scriptsize$\pm$0.01} & \textbf{0.592}{\scriptsize$\pm$0.003}\\
 & C4$^{-\mathrm{VC}}$ & 2.12{\scriptsize$\pm$0.03}$^{a}$ & 2.92{\scriptsize$\pm$0.02} & 0.665{\scriptsize$\pm$0.017}\\
\bottomrule
\end{tabular}
\par\medskip
\textbf{(b) Neighborhood, angular, and spread metrics}\par\smallskip
\begin{tabular}{llcccc}
\toprule
Scene & Config & TW$\uparrow$ & CT$\uparrow$ & AngleErr($^\circ$)$\downarrow$ & $\sigma_{\min}/\sigma_{\max}$\\
\midrule
\multirow{7}{*}{hall} & Centroid (constant) & -- & -- & -- & --\\
 & C0 (PCA) & 0.586 & 0.561 & 166.2 & 0.98\\
 & C1 (+GRU) & 0.573{\scriptsize$\pm$0.015} & 0.561{\scriptsize$\pm$0.004} & \textbf{29.3}{\scriptsize$\pm$0.4} & 0.97\\
 & C2 (+temporal batch) & 0.568{\scriptsize$\pm$0.011} & 0.559{\scriptsize$\pm$0.003} & 30.6{\scriptsize$\pm$0.9} & 0.90\\
 & C3 (+smooth) & \textbf{0.643}{\scriptsize$\pm$0.013} & 0.676{\scriptsize$\pm$0.011} & 32.5{\scriptsize$\pm$0.6} & 0.93\\
 & C4 (full) & 0.641{\scriptsize$\pm$0.010} & \textbf{0.677}{\scriptsize$\pm$0.011} & 29.9{\scriptsize$\pm$0.3} & 0.92\\
 & C4$^{-\mathrm{VC}}$ & 0.532{\scriptsize$\pm$0.006} & 0.533{\scriptsize$\pm$0.002} & 27.2{\scriptsize$\pm$0.1} & 0.18 (collapse)\\
\midrule
\multirow{7}{*}{office} & Centroid (constant) & -- & -- & -- & --\\
 & C0 (PCA) & 0.619 & 0.581 & 147.8 & 0.89\\
 & C1 (+GRU) & 0.606{\scriptsize$\pm$0.005} & 0.583{\scriptsize$\pm$0.003} & 44.0{\scriptsize$\pm$1.0} & 0.94\\
 & C2 (+temporal batch) & 0.605{\scriptsize$\pm$0.007} & 0.579{\scriptsize$\pm$0.002} & 45.5{\scriptsize$\pm$0.6} & 0.89\\
 & C3 (+smooth) & \textbf{0.644}{\scriptsize$\pm$0.005} & 0.611{\scriptsize$\pm$0.002} & 45.0{\scriptsize$\pm$0.9} & 0.95\\
 & C4 (full) & 0.642{\scriptsize$\pm$0.003} & \textbf{0.615}{\scriptsize$\pm$0.002} & \textbf{42.8}{\scriptsize$\pm$0.1} & 0.96\\
 & C4$^{-\mathrm{VC}}$ & 0.586{\scriptsize$\pm$0.005} & 0.578{\scriptsize$\pm$0.010} & 41.5{\scriptsize$\pm$0.2} & 0.39 (collapse)\\
\bottomrule
\end{tabular}
\par\smallskip
\begin{minipage}{\linewidth}
\scriptsize $^{a}$Collapse artifact: the seemingly low error co-occurs with
$\sigma_{\min}/\sigma_{\max}{=}0.39$ and degraded TW/CT; see Sec.~\ref{sec:discussion}.
\end{minipage}
\end{table}

\begin{table}[!t]
\centering
\caption{Baselines with the same 20-d features and metrics: classic DR on
single frames, and methods that see the same 5-frame window (one run
each; MLP and C4: 5-seed means). Bold: best per column, centroid
excluded. LDO: leave-day-out CE50 on unseen days (m, mean$\pm$std over
day folds).}
\label{tab:baselines}
\setlength{\tabcolsep}{3.6pt}
\footnotesize
\begin{tabular}{llcccccc}
\toprule
 & & \multicolumn{5}{c}{Transductive} & LDO\\
\cmidrule(lr){3-7}\cmidrule(lr){8-8}
Scene & Method & CE50$\downarrow$ & CE90$\downarrow$ & KS$\downarrow$ & TW$\uparrow$ & CT$\uparrow$ & CE50$\downarrow$\\
\midrule
\multirow{8}{*}{hall}
& Centroid          & 3.26 & 4.83 & -- & -- & -- & 3.24{\scriptsize$\pm$0.04}\\
& UMAP              & 3.25 & 4.83 & 0.593 & 0.526 & 0.516 & --\\
& $t$-SNE$^{a}$     & 3.12 & 4.71 & 0.571 & \textbf{0.645} & 0.561 & --\\
& Isomap$^{b}$      & 3.21 & 4.85 & 0.749 & 0.551 & 0.527 & --\\
& PCA, window       & 3.18 & 4.83 & 0.752 & 0.572 & 0.568 & 3.14{\scriptsize$\pm$0.03}\\
& SFA, window       & 2.96 & 4.57 & 0.556 & 0.601 & 0.605 & 2.93{\scriptsize$\pm$0.03}\\
& MLP, C4 obj.$^{c}$& 2.56 & 4.26 & \textbf{0.524} & \textbf{0.645} & \textbf{0.677} & \textbf{2.41}{\scriptsize$\pm$0.03}\\
& \textbf{C4 (ours)}& \textbf{2.53} & \textbf{4.22} & 0.537 & 0.641 & \textbf{0.677} & 2.46{\scriptsize$\pm$0.06}\\
\midrule
\multirow{8}{*}{office}
& Centroid          & 2.25 & 2.92 & -- & -- & -- & 2.26{\scriptsize$\pm$0.07}\\
& UMAP              & 2.25 & 2.92 & 0.591 & 0.589 & 0.535 & --\\
& $t$-SNE           & 2.18 & 2.93 & \textbf{0.573} & \textbf{0.671} & 0.578 & --\\
& Isomap$^{b}$      & 2.20 & 2.92 & 0.774 & 0.639 & 0.556 & --\\
& PCA, window       & 2.17 & 2.91 & 0.790 & 0.598 & 0.590 & 2.22{\scriptsize$\pm$0.03}\\
& SFA, window       & \textbf{2.06} & 2.94 & 0.585 & 0.649 & \textbf{0.630} & 2.17{\scriptsize$\pm$0.06}\\
& MLP, C4 obj.$^{c}$& 2.16 & 2.93 & 0.611 & 0.618 & 0.612 & 2.15{\scriptsize$\pm$0.05}\\
& \textbf{C4 (ours)}& 2.14 & \textbf{2.89} & 0.592 & 0.642 & 0.615 & \textbf{2.11}{\scriptsize$\pm$0.09}\\
\bottomrule
\multicolumn{8}{l}{\scriptsize $^{a}$hall: 30k-point subsample (fixed seed), office: full data; $^{b}$10k-point subsample.}\\
\multicolumn{8}{l}{\scriptsize $^{c}$4-layer MLP on the flattened window; C4 losses, sampler, and schedule. --: not run.}
\end{tabular}
\end{table}

\subsection{Results and Discussion}\label{sec:discussion}
\begin{figure}[t]
\centering
\includegraphics[width=1.0\linewidth]{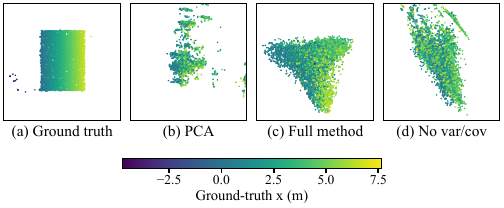}
\caption{Hall ground truth (a) and charts (b)--(d) for the same 6000
samples, colored by the true $x$ coordinate. Charts have no absolute
scale, so each panel is rotated onto the ground truth and scaled to unit
RMS radius;
1.8\% of the PCA points fall outside the common range. Without var/cov
(d) the chart collapses toward a line.}
\label{fig:charts}
\end{figure}

\textbf{Effect of temporal smoothness.} Adding the smoothness loss
(C2$\rightarrow$C3) reduces hall CE50 from 3.20 to 2.52\,m and KS from
0.71 to 0.54, while CT increases from 0.56 to 0.68
(Fig.~\ref{fig:charts}). C1 and C2 remain close to PCA in median error.
With matched five-frame windows (Table~\ref{tab:baselines}), PCA reaches
3.18\,m and linear SFA reaches 2.96\,m. A four-layer MLP trained with
the C4 losses reaches $2.56\pm0.19$\,m, close to the GRU result. These
comparisons attribute most of the measured improvement to the temporal
objective; either nonlinear encoder improves on linear SFA by about
0.4\,m.

In the office, C0--C4 median errors are close to the 2.25\,m centroid
baseline, and their CE90 values are also similar. The similarity fit
contracts the full-method chart to 23\% of the true spread (hall: 55\%),
concentrating predictions near the room center. Scale-free metrics
provide additional evidence: KS improves from 0.81 for PCA to 0.59 for
C4. Linear SFA is competitive in this scene and gives a lower CE50
(2.06\,m) and higher CT (0.630) than C4.

\textbf{Effect of the gyroscope term.} The GRU variants reduce
AngleErr from
$166^{\circ}$/$148^{\circ}$ (PCA) to $27$--$46^{\circ}$, and adding the
turn loss (C3$\rightarrow$C4) lowers it from $32.5^{\circ}$ to
$29.9^{\circ}$ (hall) and from $45.0^{\circ}$ to $42.8^{\circ}$
(office), in all five paired seeds (hall 95\% confidence interval
$-3.10$ to $-2.20^{\circ}$), while hall CE50 changes by only $+0.005$\,m.

Comparison with the robot trajectory shows little short-term directional
agreement: the angle between chart and true displacement
directions is $88$--$89^{\circ}$ over 0.2--2\,s (a random chart gives
$90^{\circ}$) and only $61^{\circ}$ over 40\,s in the hall, with C3 and
C4 within $0.13^{\circ}$ at every span; in the office C4 gains
$3.4\pm0.9^{\circ}$ at 20\,s but stays at $76^{\circ}$. Even window PCA,
whose error stays at the PCA level, reaches an AngleErr of $20^{\circ}$. A low AngleErr alone therefore does not establish agreement with the
true direction of motion.

Replacing every gyroscope target with zero yields essentially the same
results as C4 (hall CE50 $2.53\pm0.14$\,m, office
2.14\,m), even on AngleErr against the real
gyroscope ($29.8^{\circ}$ vs.\ $29.9^{\circ}$, hall). On these data the
gyroscope term therefore acts as a turn-smoothing regularizer. One
reason is that most targets are near zero on raster paths (75\% below
$5^{\circ}$, median $0.7^{\circ}$). Targets over 1\,s or 5\,s spans (15\%
and 28\% above $45^{\circ}$) also yield no material improvement;
the angular residual remains above $90^{\circ}$.

\textbf{Effect of variance and covariance penalties.} Removing both terms
(C4$^{-\mathrm{VC}}$) produces a narrow chart (Fig.~\ref{fig:charts}d): $\sigma_{\min}/\sigma_{\max}$
drops to 0.18 (hall) and 0.39 (office), and TW/CT fall sharply. In the
office the collapsed chart even has the lowest CE50 (Table~\ref{tab:main},
note $a$), because squeezing a small room onto one line keeps every
prediction near its center. Removing each term separately (5 seeds)
confirms their different roles: without the variance term the chart
shrinks ($\sigma_{\min}/\sigma_{\max}$ 0.07, hall CE50 3.22\,m); without
the covariance term both axes keep unit spread, yet the chart lies on a
diagonal line (0.08, CE50 $2.53\!\to\!2.81$\,m). The spread ratio and neighborhood metrics help distinguish this
contraction from an improvement in chart geometry.

\begin{figure}[t]
\centering
\includegraphics[width=0.75\linewidth]{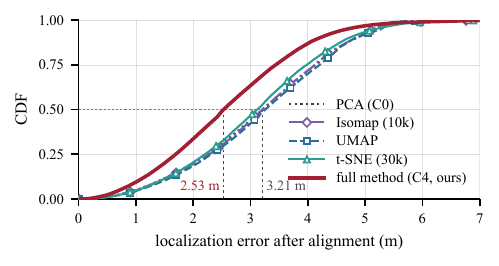}
\caption{Hall cumulative distribution (CDF) of the localization error
after alignment (seed-0 charts; $t$-SNE and Isomap on their 30k/10k
subsamples). Dotted lines mark the medians of the full method and PCA.}
\label{fig:cdf}
\end{figure}

\textbf{Classic DR baselines.} Single-frame UMAP, $t$-SNE, and Isomap
stay near the PCA level in the hall (CE50 $3.12$--$3.25$\,m, CT
$\leq0.57$; Fig.~\ref{fig:cdf}); evaluating C4 on their subsamples
changes its CE50 by at most $0.02$\,m. In the office $t$-SNE is
competitive on CE50, TW, and KS, but not on CT.

\subsection{Generalization, Robustness, and Initialization}\label{sec:robust}
\textbf{Leave-day-out evaluation.} We hold out each of the two office
days and four of the six hall days in turn. The two remaining hall days
contain fewer than 2.1k samples each and stay in training so that all
cells are represented. Normalization, encoder fitting, and Procrustes
alignment use training days only. The architecture and loss weights,
however, were chosen after preliminary experiments involving all days
(Sec.~\ref{sec:objective}). This evaluation isolates model fitting but
does not provide an independent test of model selection.

Hall C4 reaches CE50 2.46\,m, CE90 4.19\,m, and CT 0.687 on the
held-out days; C3 reaches CE50 2.44\,m. These values are close to the
transductive results (Table~\ref{tab:baselines}). In the office, C4
reaches 2.11\,m and SFA 2.17\,m. Using all days for normalization changes
CE50 by at most 0.03\,m. The conversion from chart coordinates to meters
still requires training-day position labels for alignment.

\begin{figure}[t]
\centering
\includegraphics[width=0.78\linewidth]{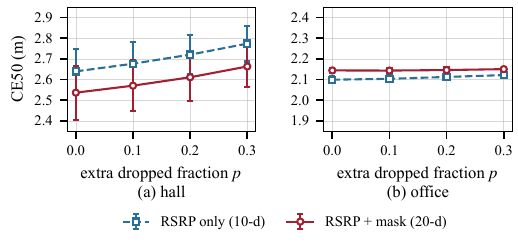}
\caption{Missing cells at test time: CE50 when an extra fraction $p$ of
the observed entries is dropped, with and without the mask (3 seeds,
mean$\pm$std; alignment fitted on clean data). Both panels span 0.6\,m.}
\label{fig:robust}
\end{figure}

\textbf{Missing cells at test time.} In use, cells may be missed more
often than in training. We therefore train on clean data and, at test
time, drop each observed entry with probability $p$ or remove one or two
whole cells (23\%/40\% of hall observations); dropped entries are
encoded like real missing ones, and the chart is aligned with the
transform fitted on clean data (Fig.~\ref{fig:robust}). Errors increase by similar amounts with and without the mask: at $p{=}0.3$ the
hall CE50 rises by about $0.13$\,m for both, and a two-cell outage costs
$0.31$ vs.\ $0.25$\,m. The mask retains an approximately $0.10$\,m advantage in the hall
under random entry removal, without a clear reduction in degradation. In the office it is
$0.04$\,m worse than RSRP alone, and both curves change little
(Fig.~\ref{fig:robust}b). The observation rates offer one possible explanation: in the hall each cell is
observed at a stable rate across days (62--85\%), whereas in the office
one cell is absent on one day and observed 91\% of the time on the
other, and the corridor cell only 31\%; the mask can therefore encode collection-day differences as well as
location.

\textbf{Temporal gaps.} The smoothness loss mixes pairs at
several time gaps (Sec.~\ref{sec:objective}). Keeping only adjacent pairs
costs $0.50$\,m in the hall ($3.03\pm0.09$\,m); adding the 2- and
5-frame pairs recovers most of it ($2.69\pm0.20$\,m); the far pairs
alone give PCA-level charts ($3.19$\,m), although they carry 53--59\% of
the first-order loss. These results support using local pairs at
multiple temporal gaps. Including the far pairs reduces CE50 by a
further $0.16$\,m and reduces variation across seeds. Their attraction
between distant samples is counteracted by the variance penalty. The office is
insensitive ($2.15$--$2.20$\,m in all variants), and masking session
boundaries has no material effect.

\textbf{Pretraining.} Because real inputs contain missing cells, we also
pretrain the GRU for 60 epochs to reconstruct whole RSRP channels masked
like real missing cells, and then run the
unchanged C4 training. This lowers the hall CE50 from $2.53\pm0.14$ to
$2.41\pm0.02$\,m (5 seeds) and leaves the office
unchanged. Training C4 for 180 epochs without pretraining, the same
number of epochs, reaches $2.47\pm0.10$\,m. The lower mean error
and smaller seed variation with pretraining suggest a benefit from
initialization, although these results alone do not establish
statistical significance.

\textbf{Limitations.} Both scenes are in one building, and the study does
not establish transfer to other buildings or hand-held devices. The
tested charts show little directional agreement over short time spans;
the turn losses did not resolve this limitation. The ten-cell input is
site-specific, so new cell clusters require an expanded input and
retraining on their logs. Preliminary design choices used all collection
days, leaving potential model-selection bias in the leave-day-out
results. Finally, global alignment uses many reference positions. The
reported errors therefore assess chart quality under this alignment
protocol and do not establish positioning accuracy with sparse calibration.

\section{Conclusion}
Short windows of commodity RSRP measurements support channel charting
when trained with temporal smoothness and variance/covariance
regularization. In the hall, median error after alignment decreases
from 3.21\,m for PCA to 2.53\,m. Matched-window baselines show that a
nonlinear temporal objective accounts for most of this improvement,
with similar results from GRU and MLP encoders. Zero-target controls
indicate that the tested gyroscope loss mainly smooths the chart, while
the observed-cell mask has different effects in the two scenes.
Leave-day-out results are comparable to the transductive results but
retain the limitations of prior model selection. Evaluation on new
collection days and with sparse calibration would provide a stronger
test of deployment performance.

\bibliographystyle{plain}
\bibliography{references}
\end{document}